\documentclass[12pt,tightenlines,onecolumn,aps,superscriptaddress,prl,longbibliography]{revtex4-2}
\usepackage[a4paper,margin=23mm]{geometry}

\usepackage{graphicx}
\usepackage{bm}

\usepackage{xcolor}
\usepackage[colorlinks=true,citecolor=blue,linkcolor=magenta]{hyperref}
\usepackage{orcidlink}

\usepackage[latin9]{inputenc}
\usepackage{amsmath}
\usepackage{amssymb}
\usepackage{graphicx}
\usepackage{verbatim}
\usepackage{bm}
\usepackage{color}

\usepackage{graphicx,epsfig,amsfonts,amssymb}
\usepackage{bm}
\usepackage{times}
\usepackage{lipsum}
\usepackage{verbatim}

\newcommand{\bqe}{\begin{eqnarray}}
\newcommand{\eqe}{\end{eqnarray}}

\newcommand{\be}{\begin{equation}}
\newcommand{\ee}{\end{equation}}

\begin{document}
\title{Integrable Landau--Zener Hamiltonians of Majorana fermions}
\author{Bhavay Tyagi\orcidlink{0000-0001-6628-7903}}\email{btyagi@uh.edu}
\affiliation{Theoretical Division, Los Alamos National Laboratory, Los Alamos, New Mexico 87545, USA}
\affiliation{Department of Physics, University of Houston, Houston, Texas 77204, USA}
\author{Nikolai A. Sinitsyn\orcidlink{0000-0002-0746-0400}}\email{nsinitsyn@lanl.gov}
\affiliation{Theoretical Division, Los Alamos National Laboratory, Los Alamos, New Mexico 87545, USA}

\begin{abstract}
\normalsize
We introduce a family of $N$ explicitly time-dependent integrable
multistate Landau--Zener (MLZ) Hamiltonians, $H_1,\ldots,H_N$. Physically, they describe a Majorana fermion interacting with $N$  charged fermions, with  linearly time-dependent energy levels and additional Coulomb-like interactions.  
The model is a many-body system that has only linear time-dependent or constant parameters in all $N$ commuting Hamiltonians.
\end{abstract}
\maketitle
\section{Introduction}

The multistate Landau--Zener (MLZ) problem starts from the
time-dependent Schr\"odinger equation \cite{SinitsynPokrovsky2026},
\begin{equation}
 i\frac{d}{dt}|\psi(t)\rangle=H(t)|\psi(t)\rangle,\qquad
 H(t)=A+Bt, \label{eq:mlz}
\end{equation}
where $A$ and $B$ are constant Hermitian matrices. In a diabatic basis,
$B$ is diagonal and its eigenvalues give the slopes of the diabatic levels.
The off-diagonal elements of $A$, called transition couplings, couple those levels.
For a generic MLZ model, an analytical solution for the transition
amplitudes between diabatic states over a complete sweep remains unknown.
Exact solutions are available for Hamiltonians that belong to a suitable
integrable family.

A previously known family called the multitime Landau--Zener family
extends the MLZ problem to a vector of $N$ time variables
$\boldsymbol\tau=(\tau_1,\ldots,\tau_N)$
\cite{ChernyakSinitsynSun2018,chernyak-20mtlz,LiSun2026}.
Each of the $N$ Hamiltonians has a constant term and a term linear in
$\boldsymbol\tau$
\begin{equation}
 H_\mu(\boldsymbol\tau)=O_\mu+
 \sum_{\nu=1}^N\tau_\nu B_{\mu\nu},
 \qquad \mu=1,\ldots,N, \label{eq:linear-family}
\end{equation}
where $O_\mu$ and $B_{\mu\nu}$ are constant Hermitian operators.
The multitime state $|\Psi\rangle$ obeys the multitime Schr\"odinger equation
\begin{equation}
 i\frac{\partial}{\partial\tau_\mu}|\Psi\rangle
 =H_\mu(\boldsymbol\tau)|\Psi\rangle,
 \qquad \mu=1,\ldots,N. \label{eq:multitime}
\end{equation}
Fixing $\tau_2,\ldots,\tau_N$ and taking $t=\tau_1$, the physical time, recovers
Eq.~\eqref{eq:mlz} with $H=H_1$. The multitime Schr\"odinger
equations~\eqref{eq:multitime} are compatible when every pair of
Hamiltonians satisfies
\begin{equation}
 [H_\mu,H_\nu]=0,\qquad
 \frac{\partial H_\nu}{\partial\tau_\mu}
 =\frac{\partial H_\mu}{\partial\tau_\nu}. \label{eq:conditions}
\end{equation}
To write the integrability conditions of Ref.~\cite{chernyak-20mtlz}
in coefficient form, we substitute Eq.~\eqref{eq:linear-family} into
Eq.~\eqref{eq:conditions}. Since the time variables are independent,
setting each coefficient of the resulting commutator to zero gives the
following algebra of operators
\begin{align}
 [O_\mu,O_\nu]&=0, \label{eq:c00}\\
 [B_{\mu\alpha},O_\nu]+[O_\mu,B_{\nu\alpha}]&=0, \label{eq:c10}\\
 [B_{\mu\alpha},B_{\nu\alpha}]&=0, \label{eq:c20}\\
 [B_{\mu\alpha},B_{\nu\beta}]
 +[B_{\mu\beta},B_{\nu\alpha}]&=0\quad(\alpha\ne\beta).
 \label{eq:c21}
\end{align}
Equality of the cross derivatives in Eq.~\eqref{eq:conditions} gives
\begin{equation}
 B_{\mu\nu}=B_{\nu\mu}, \qquad \mu,\nu=1,\ldots,N.
 \label{eq:Bsymmetric}
\end{equation}

For an arbitrary number $N$ of spins, Ref.~\cite{chernyak-20mtlz}
presents a pair of Hamiltonians that satisfy Eqs.~\eqref{eq:linear-family}
and \eqref{eq:conditions}, but the physical meaning of these models has
remained elusive. The spin representation of the simplest of these
Hamiltonians, which were called gamma-magnets in Ref.~\cite{chernyak-19gamma},
already looked very artificial for $N>3$. Here, we show that the most
physically natural representation of the multi-time Landau--Zener family
of $N$ Hamiltonians is a system of $N$ charged fermions that interact with
one another as well as with one or two Majorana fermions. This makes the
entire integrable family relevant to ongoing attempts to observe the
physics of Majorana fermions in condensed matter
\cite{ReadGreen2000,LevitovOrlandoMajerMooij2001,Kitaev2006,Ivanov2001,MooreRead1991,FuKane2008}
and to explore the hybridization of Majorana fermions with other
fermionic modes \cite{Cheng2014KondoMajorana,mdot1,mdot2,mdot3}.

When the explicit time dependence of the parameters is suppressed, MLZ
systems sometimes have the same Hamiltonians as Gaudin magnets
\cite{yuzbashyan-18,Pasnoori-1,Pasnoori-2}. It was discussed in
Ref.~\cite{suzuki-malla-sinitsyn-25} that, in a special limit of the
parameters, the MLZ generalization of the Tavis--Cummings model
\cite{SinitsynLi2016} reproduces the integrable time-dependent Gaudin
model, which is described by the Knizhnik--Zamolodchikov equations
\cite{sinitsyn-18prl,LiChernyakSinitsyn2018,BarikBakkerGritsevYuzbashyan2025,BarikBakkerGritsevMinarYuzbashyan2026}.
However, the opposite is not true, as solvable MLZ models do not follow
directly from the Knizhnik--Zamolodchikov equations. How distant can
solvable MLZ models be from them?

The similarity with Gaudin magnets has not helped to find any new
solvable MLZ model so far. In fact, integrable MLZ systems are described
by a richer algebra \cite{chernyak-20parallel,ChernyakSinitsyn2021}.
They generally have more free parameters ``per particle'' than Gaudin
magnets. Many known MLZ systems also do not resemble Gaudin magnets even
when all parameters are held fixed. In this sense, the family of
multi-time Landau--Zener models that we present here is particularly
distinct. Its natural degrees of freedom are Majorana fermions rather
than charged fermions, bosons, or spins.

\section{Majorana fermions and their bilinears}
We start with two \emph{hub Majoranas}, $c_0$ and $\gamma_0$. Each site
$j=1,\ldots,N$ carries two \emph{site Majoranas}, $\gamma_j$ and
$\gamma_{N+j}$. All $2N+2$ Majorana operators satisfy the Clifford algebra
\begin{equation}
 \{\eta_a,\eta_b\}=2\delta_{ab}, \qquad
 \eta_a,\eta_b\in\{c_0,\gamma_0,\gamma_1,\ldots,\gamma_{2N}\}.
 \label{eq:majorana-algebra}
\end{equation}
We define the Hermitian bilinears
\begin{equation}
 A_j=i\beta_j\gamma_{N+j}\gamma_j,\qquad
 D_j=ic_0\gamma_j,\qquad
 D_0=ic_0\gamma_0,\qquad
 V_j=\frac{i}{\beta_j}\gamma_{N+j}\gamma_0,                  \label{eq:building-blocks}
\end{equation}
Here the $\beta_j$ are nonzero real parameters.
Each bilinear squares to a scalar multiple of the identity,
\begin{equation}
 A_j^2=\beta_j^2,\qquad
 D_j^2=D_0^2=1,\qquad
 V_j^2=\beta_j^{-2}.                                         \label{eq:squares}
\end{equation}
The $A_j$ commute with one another and with $D_0$. We use these operators
to construct the diagonal part of the Hamiltonians in their common
eigenbasis. This diagonal part leaves the occupation of each charged
fermion unchanged. The bilinears $D_j$ and $V_j$ couple site $j$ to the hub and
mediate conversions between different states in this basis.

To give these bilinears a physical interpretation, we combine the two
Majoranas at each site $j$ into a charged fermion,
\begin{equation}
 f_j=\frac{\gamma_j-i\gamma_{N+j}}{2},\qquad
 f_j^\dagger=\frac{\gamma_j+i\gamma_{N+j}}{2}.                \label{eq:fermions}
\end{equation}
Its occupation number is $n_j=f_j^\dagger f_j$, and the bilinears take the
form
\begin{equation}
 A_j=\beta_j(2n_j-1),\qquad
 D_j=ic_0(f_j+f_j^\dagger),\qquad
 V_j=-\frac{1}{\beta_j}(f_j-f_j^\dagger)\gamma_0.             \label{eq:fermion-form}
\end{equation}
The first relation shows that $A_j$ is diagonal in the occupation basis.
The operators $D_j$ and $V_j$ change the occupation of site $j$ through
the hub Majoranas $c_0$ and $\gamma_0$, respectively.

\section{Operator generating functions}

The diagonal operators $A_j$ in Eq.~\eqref{eq:building-blocks} generate
a finite-dimensional algebra. The $A_j$ commute, and their scalar squares
in Eq.~\eqref{eq:squares} let us reduce any product to at most one factor
per site, up to a scalar. The $2^N$ products over subsets of sites
therefore span the algebra, with the empty product giving the identity.
We collect the elementary symmetric polynomials $e_r(A)$ in the
generating function
\begin{equation}
 E(z)\equiv\prod_{j=1}^N(1+A_jz)
 =\sum_{r=0}^N e_r(A)z^r.                                   \label{eq:Edef}
\end{equation}
For example,
\begin{equation}
 e_0(A)=1,\quad
 e_1(A)=\sum_jA_j,\quad
 e_2(A)=\sum_{j<k}A_jA_k,\quad
 e_N(A)=A_1\cdots A_N.                                       \label{eq:elementary}
\end{equation}
We also use products with the factor for site $j$ or the factors for sites
$j$ and $k$ omitted, respectively,
\begin{equation}
 E_j(z)\equiv \prod_{k,\, k\ne j}(1+A_kz), \qquad  E_{jk}(z)\equiv \prod_{\ell,\,\ell\ne j,k}(1+A_\ell z), \qquad j,k=1,\ldots,N.                             \label{eq:Ej}
\end{equation}

Note that, for $r\ge2$, $e_r(A)$ is a sum of diagonal $r$-body
interactions among the charged fermions. Each term multiplies the
weighted centered
occupations $\beta_j(2n_j-1)$ from Eq.~\eqref{eq:fermion-form} over $r$
distinct sites.
We also define,
\begin{align}
 K(z,w)&=
 \frac{E(z)E(w)-\prod_{j=1}^N(1+\beta_j^2zw)}{z+w},           \label{eq:Kdef}\\
 P(z)&=\sum_{j=1}^Ng_jD_jE_j(z),                              \label{eq:Pdef}\\
 F(z)&=D_0E(z),                                               \label{eq:Fdef}\\
 W&=\sum_{j=1}^Ng_jV_j,\qquad
 S=\sum_{j=1}^N\frac{A_j}{\beta_j^2},                        \label{eq:WSdef}
\end{align}
where $g_j$ in $P(z)$ and $W$ are real coupling constants.
To show that $K(z,w)$ is a polynomial, we set $w=-z$ in the numerator
of Eq.~\eqref{eq:Kdef}. Equations~\eqref{eq:squares} and \eqref{eq:Edef} give
\begin{equation}
 E(z)E(-z)=\prod_{j=1}^N(1-A_j^2z^2)
 =\prod_{j=1}^N(1-\beta_j^2z^2),                              \label{eq:Kpolynomial}
\end{equation}
which equals the second term in the numerator. The numerator
is divisible by $z+w$, so $K(z,w)$ is a polynomial, as are $P(z)$ and $F(z)$.
We expand them as
\begin{equation}
 K(z,w)=\sum_{r,s}K_{rs}z^rw^s,\qquad
 P(z)=\sum_rP_rz^r,\qquad
 F(z)=\sum_rF_rz^r.                                          \label{eq:coefficients}
\end{equation}
Using $E(0)=1$ in Eq.~\eqref{eq:Kdef} gives $K(0,w)$ and its constant
term $K_{00}$,
\begin{equation}
 K(0,w)=\frac{E(w)-1}{w}
 =e_1(A)+e_2(A)w+\cdots+e_N(A)w^{N-1}, \quad K_{00} =e_1(A).                     \label{eq:Kfirstrow}
\end{equation}

The coefficients of $P(z)$ and $F(z)$ are
\begin{equation}
 P_r=\sum_jg_jD_j e_r\bigl(A^{(j)}\bigr),\qquad
 F_r=D_0e_r(A),                                               \label{eq:PFcoefficients}
\end{equation}
where $A^{(j)}$ means that $A_j$ is omitted. This follows from the
definitions of $E_j(z)$ and $P(z)$ in Eqs.~\eqref{eq:Ej} and
\eqref{eq:Pdef}. The coefficient $F_r$ preserves all site occupations.
The $j$th term of $P_r$ can change the occupation at site $j$ through
$D_j$, with a weight set by the occupations at the other sites.

\section{The family of \texorpdfstring{$N$}{N} Hamiltonians}
\label{sec:family}

Our {\it main result} is the following integrable multitime Landau--Zener
family of $N$ Hamiltonians of the form in Eq.~\eqref{eq:linear-family},
built from the $2N+2$ Majorana operators in Eq.~\eqref{eq:majorana-algebra},
\begin{align}
 H_1={}&P_0+\tau_1K_{00}+\tau_2F_0
 +\sum_{\nu=3}^N(-1)^\nu\tau_\nu K_{0,\nu-2},                 \label{eq:H1}\\
 H_2={}&-W+\tau_1F_0+\tau_2S
 +\sum_{\nu=3}^N(-1)^\nu\tau_\nu F_{\nu-2},                   \label{eq:H2}\\
 H_\mu={}&(-1)^\mu\left[
 P_{\mu-2}+\tau_1K_{\mu-2,0}+\tau_2F_{\mu-2}
 +\sum_{\nu=3}^N(-1)^\nu\tau_\nu K_{\mu-2,\nu-2}
 \right],
 \quad 3\le\mu\le N.                                            \label{eq:Hmu}
\end{align}
The Hamiltonians contain only even products of Majorana operators and
therefore commute with the time-independent operator
\begin{equation}
 X=D_0\prod_{j=1}^N A_j.                                     \label{eq:X}
\end{equation}
The operator $X$ is proportional to the total fermion parity of the
site and hub modes. Its square, $X^2=\prod_{j=1}^N\beta_j^2$, is a number,
and the two eigenspaces of $X$ have even and odd parity. Every $H_\mu$
preserves both, so the Hilbert space of each Hamiltonian splits into two
invariant subspaces.

In the next section, we prove that the $H_\mu$ realize an integrable
multitime Landau--Zener family of Hermitian operators.

\section{Proof of Integrability}
\label{sec:proof}

Our goal is to prove that {\it For $N\ge2$, arbitrary real $g_j$, and nonzero real $\beta_j$, the
Hamiltonians in Eqs.~\eqref{eq:H1}--\eqref{eq:Hmu} satisfy the
integrability conditions in Eqs.~\eqref{eq:c00}--\eqref{eq:Bsymmetric}}.

The coefficients of the time variables in Eqs.~\eqref{eq:H1}--\eqref{eq:Hmu}
lie in the commuting algebra generated by $A_1,\ldots,A_N,D_0$.
Thus Eqs.~\eqref{eq:c20} and \eqref{eq:c21} hold trivially. Comparing the coefficient of
$\tau_\nu$ in $H_\mu$ with that of $\tau_\mu$ in $H_\nu$ gives
Eq.~\eqref{eq:Bsymmetric}, using $K_{rs}=K_{sr}$ from the symmetry
$K(z,w)=K(w,z)$. Hence, the nontrivial part is to prove Eqs.~\eqref{eq:c00} and
\eqref{eq:c10} for arbitrary $N$.

\subsection{Integrability in terms of polynomial coefficients}
Let us introduce the labels:
\begin{equation}
 d_1=0,\quad d_\mu=\mu-2\quad (3\le\mu\le N),\quad
 \epsilon_\mu=(-1)^{d_\mu}.                                  \label{eq:degree}
\end{equation}
For $\mu,\nu\ne2$, by comparing Eqs. \eqref{eq:H1} and \eqref{eq:Hmu} to \eqref{eq:linear-family}, we read out that
\begin{equation}
 O_\mu=\epsilon_\mu P_{d_\mu},\qquad
 B_{\mu\nu}=\epsilon_\mu\epsilon_\nu K_{d_\mu d_\nu}.         \label{eq:regularcoefficients}
\end{equation}
By comparing (\ref{eq:H2}) to \eqref{eq:linear-family} we find
\begin{equation}
 O_2=-W,\qquad
 B_{2\mu}=B_{\mu2}=\epsilon_\mu F_{d_\mu}\quad(\mu\ne2),\qquad
 B_{22}=S.                                                    \label{eq:secondcoefficients}
\end{equation}

Substituting (\ref{eq:regularcoefficients}) into \eqref{eq:c10}, for all three indices different from
$2$, we find that condition~\eqref{eq:c10} is satisfied when
\begin{equation}
 [K_{d_\mu d_\alpha},P_{d_\nu}]
 -[K_{d_\nu d_\alpha},P_{d_\mu}]=0, \quad \mu, \alpha, \nu \ne 2,
 \label{KP-comm}
\end{equation}
whereas for $\nu=2$ and $\alpha\ne2$, equations~\eqref{eq:c10}, (\ref{eq:regularcoefficients}) and (\ref{eq:secondcoefficients}) require that
\begin{equation}
 [K_{rs},-W]+[P_r,F_s]=0,    \qquad r,s=0,\ldots,N-2.                         \label{eq:coefficientKW}
\end{equation}
When $\nu=\alpha=2$ and $\mu\ne2$,
\eqref{eq:c10} with (\ref{eq:secondcoefficients}) gives
\begin{equation}
 [F_{d_\mu},-W]+[P_{d_\mu},S]=0, \qquad \mu\ne2.                              \label{eq:coefficientFS}
\end{equation}

For $\mu,\nu\ne2$ and $\alpha=2$, Eq.~\eqref{eq:c10} reduces to
$[P_r,F_s]-[P_s,F_r]=0$, with $r=d_\mu$ and $s=d_\nu$.
Equation~\eqref{eq:coefficientKW} and the symmetry $K_{rs}=K_{sr}$
give $[P_r,F_s]=[K_{rs},W]=[P_s,F_r]$, as required.

Thus, the proof of the condition~(\ref{eq:c10}) for the entire family is equivalent to proving equations (\ref{KP-comm}), (\ref{eq:coefficientKW}), and (\ref{eq:coefficientFS}).
Analogously, to satisfy the remaining condition~(\ref{eq:c00}), we must satisfy relations
\begin{equation}
    [P_{d_\nu},P_{d_\mu}]=0, \qquad \nu,\mu \ne 2,
    \label{oo1}
\end{equation}
\begin{equation}
    [P_{d_\mu},W]=0, \qquad \mu \ne 2.
    \label{oo2}
\end{equation}
The
generating polynomials in \eqref{eq:Kdef}--\eqref{eq:WSdef} were chosen so that  these identities for arbitrary indices follow from only several commutation relations for these polynomials.

\subsection{Reflection formulas}
Consider an operation, $r_j$, such that for a fixed $j$, it changes the signs of $A_j$ and $D_0$, leaving the other
$A_k$ unchanged.    The Majorana algebra implies that for any polynomial $C$ in the commuting operators
$A_1,\ldots,A_N,D_0$ the following relations are satisfied:
\begin{equation}
 D_jC=r_j(C)D_j,\qquad
 V_jC=r_j(C)V_j.                                              \label{eq:reflection-action}
\end{equation}

 Indeed, the operator $D_j$ shares
one Majorana with $A_j$ and one with $D_0$.  Hence it anticommutes with
both of them and commutes with all $A_k$ at $k\ne j$.  The same statement
holds for $V_j$.  Therefore, for any monomial in the commuting variables
$A_1,\ldots,A_N,D_0$, moving $D_j$ or $V_j$ from the left to the right
changes the signs of $A_j$ and $D_0$.  This proves equation~\eqref{eq:reflection-action}.

 Since
\begin{equation}
 r_jE(z)=(1-A_jz)E_j(z),                                     \label{eq:reflectedE}
\end{equation}
the change of the kernel in \eqref{eq:Kdef} is
\begin{equation}
\begin{aligned}
 r_jK(z,w)-K(z,w)
 &=
 \frac{(1-A_jz)(1-A_jw)-(1+A_jz)(1+A_jw)}
 {z+w}E_j(z)E_j(w) \\
 &=-2A_jE_j(z)E_j(w).
\end{aligned}                                               \label{eq:reflection}
\end{equation}
This is the central identity of the proof.
It factorizes into one copy of $E_j$ for each of the two arguments of the
kernel.

Two additional useful relations follow directly
from \eqref{eq:building-blocks}:
\begin{align}
 D_jD_0=A_jV_j,     \qquad
 D_0V_j=-\frac{A_jD_j}{\beta_j^2}.                            \label{eq:D0V}
\end{align}
They can be verified by writing bilinear operators in terms of Majoranas:
\begin{equation*}
 (ic_0\gamma_j)(ic_0\gamma_0)
 =\gamma_j\gamma_0
 =(i\beta_j\gamma_{N+j}\gamma_j)
 \left(\frac{i}{\beta_j}\gamma_{N+j}\gamma_0\right),
\end{equation*}
\begin{equation*}
 (ic_0\gamma_0)(\frac{i}{\beta_j}\gamma_{N+j}\gamma_0)
 =-\frac{\gamma_{N+j}c_0}{\beta_j} =-\frac{\left(i\beta_j\gamma_{N+j}\gamma_j \right)(ic_0\gamma_j)}{\beta_j^2}.
\end{equation*}

\subsection{Proof of equation~(\ref{KP-comm})}
 From \eqref{eq:reflection-action} and
\eqref{eq:reflection},
\begin{align}
 [K(z,w),D_jE_j(u)]
 =D_j\bigl[r_jK(z,w)-K(z,w)\bigr]E_j(u)
 =2A_jD_jE_j(z)E_j(w)E_j(u).                                \label{eq:KPsite}
\end{align}
After multiplication both sides of (\ref{eq:KPsite}) by $g_j$ and summation over $j$,
\begin{equation}
 [K(z,w),P(u)]
 =2\sum_jg_jA_jD_jE_j(z)E_j(w)E_j(u).                         \label{eq:KPidentity}
\end{equation}
The right-hand side is symmetric in $z,w,u$.
The coefficient of $z^rw^su^t$ on the left-hand side of (\ref{eq:KPidentity}) equals the coefficient of $z^tw^su^r$. Hence, $[K_{rs},P_t]=[K_{ts},P_r]$, which proves (\ref{KP-comm}).

\subsection{Proof of equation~(\ref{eq:coefficientKW})}

Similarly,
\begin{align}
 [K(z,w),V_j]
 =V_j\bigl[r_jK(z,w)-K(z,w)\bigr]
 =2A_jV_jE_j(z)E_j(w).                                      \label{eq:KVmain}
\end{align}
Multiplication of both sides in (\ref{eq:KVmain}) by $g_j$ and summation over $j$ gives
\begin{equation}
 [K(z,w),W]
 =2\sum_jg_jA_jV_jE_j(z)E_j(w).                               \label{eq:KWleft}
\end{equation}

Using the second equation in \eqref{eq:D0V}, one also finds
\begin{equation}
 [D_jE_j(z),F(w)]
 =2A_jV_jE_j(z)E_j(w).                                       \label{eq:DFlocal}
\end{equation}
To verify this, one may write
$E(w)=(1+A_jw)E_j(w)$ and move $D_j$ through the factor
$(1+A_jw)$.  The two terms that remain contain $D_jD_0$, which can be
replaced by $A_jV_j$ using the first equation in \eqref{eq:D0V}. The factors emerging from $A_jw$ eventually cancel one another, leaving  the right hand side in (\ref{eq:DFlocal}).

By multiplying equation (\ref{eq:DFlocal}) by $g_j$ and summing over $j$ we find
\begin{equation}
 [P(z),F(w)]
 =2\sum_jg_jA_jV_jE_j(z)E_j(w).                               \label{eq:KWright}
\end{equation}
Comparing (\ref{eq:KWleft}) and  (\ref{eq:KWright}), we verify that
\begin{equation}
 [K(z,w),W]=[P(z),F(w)].                                     \label{eq:KWidentity}
\end{equation}
Finally, looking at coefficients at powers of $z$ and $w$ in (\ref{eq:KWidentity}), we obtain equation~(\ref{eq:coefficientKW}).

\subsection{Proof of equation~(\ref{eq:coefficientFS})}

To prove that
\begin{equation}
 [F(z),-V_j]+[D_jE_j(z),S]=0,                                \label{eq:FSlocal}
\end{equation}
in the first commutator, we use the second of eqauations in \eqref{eq:D0V}; and  in the second commutator we
use $D_jA_j=-A_jD_j$.  The two resulting terms are opposite.  Summing
\eqref{eq:FSlocal} with weights $g_j$ over $j$ then gives
\begin{equation}
 [F(z),-W]+[P(z),S]=0.                                       \label{eq:FSidentity}
\end{equation}
Coefficients of this relation at powers of $z$ verify validity of   equation~(\ref{eq:coefficientFS}).

\subsection{Proof of equation~(\ref{oo1})}
For $j\ne k$, direct multiplication gives
\begin{equation}
 [D_jE_j(z),D_kE_k(w)]
 =2D_jD_k(1-A_jA_kzw)E_{jk}(z)E_{jk}(w).                     \label{eq:PPpair}
\end{equation}
The right-hand side in (\ref{eq:PPpair}) changes sign under  interchange $j\leftrightarrow k$ and, simultaneously, $z\leftrightarrow w$
 because $D_jD_k=-D_kD_j$.  Therefore, after multiplying (\ref{eq:PPpair}) by $g_jg_k$ and summing over $j$ and $k$, the sums on the right hand side will contain pairs of terms
 with indices $(j,k)$ and $(k,j)$ that cancel  one another, making the entire double sum zero, and leaving
\begin{equation}
 [P(z),P(w)]=0.                                              \label{eq:PPproof}
\end{equation}
Taking the coefficient in (\ref{eq:PPproof}) at power $z^rw^s$, we find equation~(\ref{oo1}).

\subsection{Proof of equation~(\ref{oo2})}
For the commutator with $W$, the terms with equal indices commute.  For
$j\ne k$, it is straightforward to find
\begin{equation}
 [D_jE_j(z),V_k]
 =-2zD_jV_kA_kE_{jk}(z).                                    \label{eq:PWpair}
\end{equation}
The relation $V_kA_k=-A_kV_k$ produces the factor $z$ and the factor of
two in \eqref{eq:PWpair}.  No higher-order term is left because
$E_{jk}(z)$ commutes with both operators.
The operation  $k\leftrightarrow j$ on the left hand side in (\ref{eq:PWpair}) produces the same expression but with opposite sign because
\begin{equation}
 D_jV_kA_k=-D_kV_jA_j.                                       \label{eq:crossidentity}
\end{equation}
Hence, after multiplying by $g_jg_k$ and summing over $j$ and $k$, all terms on the right of (\ref{eq:PWpair}) cancel in pairs, leaving
\begin{equation}
 [P(z),W]=0.                                                  \label{eq:PWproof}
\end{equation}
At powers of $z$, this reproduces equation~(\ref{oo2}). This completes our proof of all integrability conditions.

\section{Discussion}
To see the physical content of $H_1$, we substitute the coefficients
\begin{equation}
 K_{00}=e_1(A),\quad
 K_{0r}=e_{r+1}(A),\quad
 P_0=\sum_jg_jD_j,\quad F_0=D_0,                                 \label{eq:firstcoefficients}
\end{equation}
into Eq.~\eqref{eq:H1} to obtain
\begin{align}
 H_1=\tau_1\sum_jA_j+\tau_2D_0+\sum_jg_jD_j
 +\sum_{\nu=3}^N(-1)^\nu\tau_\nu e_{\nu-1}(A).               \label{eq:H1explicit}
\end{align}

At $\tau_2=0$, $\gamma_0$ decouples from $H_1$ and the charged fermions
hybridize with $c_0$ alone. The $g_j$ terms change individual occupations
while preserving total fermion parity. In a sweep of $\tau_1$, the
site energies vary linearly, with the fixed $\tau_3,\ldots,\tau_N$
controlling the diagonal Coulomb-like density interactions. A nonzero
$\tau_2$ couples the two hub Majoranas.

Setting $\tau_2=\cdots=\tau_N=0$ gives a minimal non-trivial quadratic
model of one-Majorana hybridization. Using Eq.~\eqref{eq:fermion-form} and
dropping the common energy shift $-\tau_1\sum_j\beta_j$, we obtain
\begin{equation}
 H_1(\tau_1)=\sum_{j=1}^N\left[2\tau_1\beta_j n_j
 +ig_jc_0(f_j+f_j^\dagger)\right], \qquad n_j\equiv f_j^\dagger f_j.                          \label{eq:H1quadratic}
\end{equation}

With the $\tau_\mu$ held constant, the $N$ Hamiltonians remain mutually
commuting. For fixed $\beta_j$, they depend linearly on the $2N$
parameters $\tau_\mu$ and $g_j$. Integrability can permit level crossings
that would generically be avoided in nonintegrable
models~\cite{OwusuWaghYuzbashyan2009}. The chaotic Sachdev--Ye--Kitaev (SYK)
model exhibits random-matrix level statistics and rapid information
scrambling akin to that of near-extremal black
holes~\cite{MaldacenaStanford2016,GarciaGarciaVerbaarschot2016,BagretsAltlandKamenev2017}.

It can be insightful to juxtapose properties of the chaotic SYK model
and Majorana hub models. We expect the static hub family to show
non-ergodic signatures even with occupation-changing hybridization and
Coulomb-like density interactions. Within a fixed parity sector, these include departures from
universal level repulsion and persistent differences in site occupation
expectation values between nearby eigenstates. Out-of-time-order correlators could test
whether SYK-like exponential scrambling is also suppressed. Since both models contain interacting Majorana fermions we can consider interpolating Hamiltonians of the form $\lambda H_1 + (1-\lambda)H_{\text{SYK}}$, where $\lambda \in [0,1]$, and explore how integrability emerges or disappears. We're already exploring varying the density couplings and then breaking integrability with parity-preserving
perturbations, and how it could reveal how these signatures give way to chaotic
dynamics.

\section*{Acknowledgements}
\begin{sloppypar}
The work at LANL was carried out under the auspices of the U.S. DoE through the Los Alamos National Laboratory, operated by Triad
National Security, LLC \mbox{(Contract No.~892333218NCA000001)}. The work of B.T. is supported by the National Science Foundation grant no. CHE-2404788 and the Robert A. Welch Foundation (E-1337). Authors made equal contributions to this work.
\end{sloppypar}

\noindent\textbf{AI disclosure.} GPT-6 Astra (OpenAI) assisted with polishing the proof in section V. The authors checked all generated results and take full responsibility for the
content.

\section*{Data availability}
No new data were created or analysed in this study.

\renewcommand{\bibsection}{\section*{References}}
\renewcommand{\bibfont}{\normalsize}
\bibliography{Majorana_Hub_References}

\end{document}